\documentclass[aps,prab,twocolumn,superscriptaddress]{revtex4-1}

\usepackage[printwatermark]{xwatermark}

\usepackage{amssymb}
\usepackage{lipsum}
\usepackage{amssymb}
\usepackage{bbold}
\usepackage{amssymb}
\usepackage{graphicx}
\usepackage{graphics}
\usepackage{amsmath}
\usepackage{placeins}
\usepackage{hyperref}
\usepackage[dvipsnames]{xcolor}
\usepackage{wasysym}
\usepackage{soul}
\usepackage{float}
\usepackage{array}
\usepackage{tabulary}
\usepackage{caption}
\usepackage{fancyhdr}
\usepackage{wrapfig}

\usepackage[normalem]{ulem}
\usepackage{graphicx}
\usepackage{color,soul}
\usepackage{subfigure}
\usepackage{dcolumn}
\usepackage{bm}
\usepackage{hyperref}
\usepackage{url}
\usepackage{multirow}
\hypersetup{
    colorlinks=true,
    linkcolor=blue,
    filecolor=blue,      
    urlcolor=blue,
    citecolor=blue,
}

\usepackage[makeroom]{cancel}

\definecolor{newred}{RGB}{180,20,5}

\definecolor{newlight green}{RGB}{1,129,30}

\definecolor{newblue}{RGB}{40,100,250}

\begin{document}


\author{Adam Gleichman}
\affiliation{Department of Electrical and Computer Engineering, Michigan State University, USA}

\author{Stoffel Janssens}
\affiliation{
Mechanics and Materials Unit, 
Okinawa Institute of Science and Technology, Japan}

\author{Sergey V. Baryshev}
\email{serbar@msu.edu}
\affiliation{Department of Electrical and Computer Engineering, Michigan State University, USA}
\affiliation{Department of Chemical Engineering and Materials Science, Michigan State University, USA}


\title{Nanodiamond Thin Film Growth Inside an Inverse Mold}

\maketitle

\textbf{Abstract -- Many contemporary technologies (e.g. thermal management in power electronics) demand that diamond deposition, traditionally performed on flat 2D substrates, transitions 
to deposition on 3D structures.
In this work, we study diamond deposition inside an inverse mold of a long triangular trench feature, and propose a mechanism by which nonuniform trench filling occurs, causing strong void formation and pinching off to be observed. Modifications for canonical diamond deposition models are proposed that allow for predicting the growth kinetics inside a feature. 
For trench features of characteristic length on the order of or smaller than the Debye length of the plasma, gas transport and chemical surface kinetics can accurately model the deposition taking atomic hydrogen and methyl radial chemistry into account.
The Knudsen number is a key parameter in choosing the correct gas transport regime; diffusion regime was chosen for this experiment.
The surface growth kinetics reduce to a single species starvation model to explain the growth rate quenching with the trench depth. A numerical, moving boundary model was applied to further corroborate and illustrate void formation during nanodiamond growth inside $\mathrm{\mu m}$ scale inverted molds.
The results of the analytical and numerical models have excellent agreement with experimental data.}

\section{Introduction}\label{Intro}
Diamond remains to enable a growing list of scientific and industrial uses. What started as a gemstone known for hardness; has found its way into many scientific branches thanks to its remarkable electric, electronic and thermal properties (see Fig.1 in Ref.\cite{baryshev2023scalable}). 
Among all those properties, a unique combination of diamond's high thermal conductivity and wide-bandgap made it an attractive option to complement GaN power technology in stacked heterostructures for thermal management \cite{fan_gan--diamond_2025}.

The continuing boom (DARPA THREADS program) of GaN-on-Diamond technology poses a reality check because diamond deposition is no longer a straightforward process where uniform and conformal coating can be expected on high aspect ratio/trench/fin-like heat spreading structures \cite{soleimanzadeh_seed_2021,malakoutian_diamond_2025,chandran_fabrication_2017}
. Although depositon inside recesses is commonly assumed to be uniform, it has been reported by \cite{soleimanzadeh_seed_2021,malakoutian_diamond_2025,chandran_fabrication_2017} and the paper's data that nonuniform deposition happens inside recesses that lead to feature pinching and void formation. Void formation can negate the benefit of using diamond in some applications. The lack of in-situ diagnostics to easily monitor the film growth without interfering further obscures the understanding of diamond growth in recesses. The lack of understanding of nonuniform growth and pinch-off effects has negative impact on many other diamond thin film applications. For example, there are important consequences for electrochemical and bionic devices that rely on semiconductor polycrystalline diamond thin films, where films are deposited atop high aspect ratio substrates/scaffolds. Pinch-off effect creates capping and closures of high-surface-area scaffold substrates, thereby significantly reducing electrochemically active surface area and hence the device efficiency.

The problem of maintaining conformal coating or etching in not new and is a common and well documented issue in various technological processes in microelectronics chips fabrication using Physical Vapor Deposition (PVD), Chemical Vapor Deposition (CVD), and Atomic Layer Deposition (ALD) \cite{AngelBOOK}. Gas phase kinetics of the growth precursors is at the core of achieving conformal thin film results when growing in trenches. Typically, a conformal
zone pressure-temperature diagram exists \cite{Angel_HighlyConformalPart1_2009-1} within which continuous and uniform growth rate layers are reliably deposited. In CVD, typical solutions for the conformality problem are ($i$) selective growth inhibition ($ii$) pulsed power in the reactor ($iii$) surfactant-mediated growth ($iv$) chemical-vapor inflitration ($v$) competitive adsorption between multiple precursors \cite{AngelBOOK, abelson_new_2020, Angel_HighlyConformalPart1_2009-1, Angel_HighlyConformalPart2_2009}.

In case of diamond CVD, it appears that inherent carbon allotropy may dictate a very narrow or non-existent conformal zone because diamond forms under higher (subatmospheric) pressures as compared to other semiconductor materials. 
Reactor development (started with Eversole, continued by Angus and Spitsyn groups and concluded by the invention of microwave plasma-assisted CVD at NIRIM) motivated the need for models to understand the chemistry in the reactor.
The key reaction is the balance between hydrogen and methane, where atomic hydrogen boosts methyl radical (the precursor to diamond growth) production because atomic hydrogen bonding 

\begin{equation}
\text{H} + \text{CH}_4 \rightarrow \text{CH}_3 + \text{H}_2 \quad \left(E_a=38.07~\frac{\text{kJ}}{\text{mol}}\right)
\end{equation}

\noindent
is favored over the direct decomposition of methane 

\begin{equation}
\text{CH}_4 \rightarrow \text{CH}_3 + \text{H} \quad \left(E_a=438.89~ \frac{\text{kJ}}{\text{mol}}\right). 
\end{equation}

\noindent
This balance of hydrogen and hydrocarbons means that diamond deposition is limited to surface deposition temperatures under 1,000 $^\circ$C or else the diamond risks complete renucleation into graphite. Additionally, if applications require a specific grain size of diamond (spanning from single- to micro-crystalline, to nano-crystalline, to ultra-nano-crystalline diamond) then another boundary needs to be added to the conformal zone diagram to take the grain size into account. It is so important because Single Crystal Diamond (SCD), Micro Crystalline Diamond (MCD), Nano Crystalline Diamond (NCD), and Ultra-Nano Crystalline Diamond (UNCD) are different in mechanical, electrical, and thermal properties. Given the experimental evidence of void formation and additional constraints (new for conventional CVD) put on the conformal zone phase diagram, all lead to an interesting question on what is the limit for the trench aspect ratio, form factor and geometry that reactors can fill such that a particular type of diamond is deposited.



The present paper investigates UNCD deposition in triangular trenches. Strong non-uniformities in terms of growth rates with the trench depth, resulting in void and film discontinuities were discovered. It aims to understand the growth kinetics by combining classical deposition chemistry of diamond thin films developed for flat substrates (Refs.\cite{goodwin_scaling_1993-1, goodwin_scaling_1993-2, ButlerCHP}) with classical CVD science (Refs. \cite{cale_1990, abelson_new_2020, AngelBOOK}) to provide a clear explanation to the observed growth behavior.

\section{Procedure}\label{Trans}
\subsection{Substrates}
Substrates were prepared in a class 1000 cleanroom with ultraviolet (UV) photolithography. 
The process starts with a $\mathrm{SiO_2}$ layer (500 nm) deposited by plasma-enhanced CVD. 
Trench lines, each are 30 $\mathrm{\mu m}$ in width, are patterned with a spin-coat Microposit 1813S with a prior coat of Hexamethuldisilazane (HMDS) to assist in the adhesion of the pattern to the wafer. 
This is important because the trench pattern for the process makes trenches from edge to edge of the wafer so the HMDS is needed to prevent the developed photoresist layer from breaking apart on the wafer. 
These trench lines are 76.2 mm long on the mask itself for a 50.8 mm wafer. A hard mask is developed from etching the oxide layer with a 6\% buffered hydrofluoric acid (80 nm/minute etch rate) for 6 and a quarter minutes. 
After the sample is washed out with water and dried, another wet etch step is prepared with 30 wt\% potassium hydroxide (KOH) at 60 $^\circ$C for 1 hour \cite{KOHpaper}. 
The hard mask is removed after the KOH wet etch step with another buffered 6\% HF solution and any excess oxides on the wafer. 
The wafer is finished with a 10 minutes submersion in 10 mL hydrochloric acid, 10 mL hydrogen peroxide, and 60 mL deionized water at 80 $^\circ$C to remove any ionic residues and form a small passivating layer of around 20 nm on the final trench substrate. \\
\subsection{Diamond Seeding} \label{seeding}
These trench silicon wafer substrates were seeded with nanodiamond solution ultrasonically before deposition. Substrates are cleaned before being submerged in the diamond suspension for 1 minute of ultrasound. The nanodiamond solution is sourced from Carbodeon $\mathrm{\mu}$Diamond Hydrogen D which contains 4-6 nanometer sized diamond particles in a suspended solution. We assume that the diamond particles uniformly cover the substrate surface for our experiments because the solution contains 4-6 nm diamond seeds which are more than 2 orders of magnitude smaller than the features of the silicon trench \cite{nikhar_dynamic_2020}.

\subsection{Diamond Deposition Process}
\begin{figure}[ht!]
    \centering
    \includegraphics[width=1\linewidth]{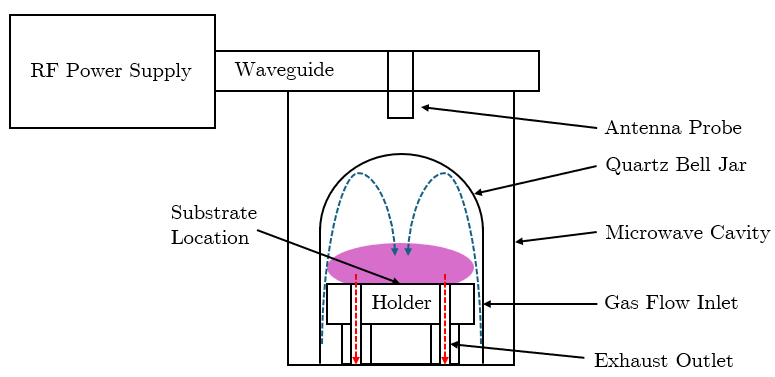}
    \caption{Simplified diagram of diamond MPACVD reactor.}
    \label{fig:ReactorGasFlow}
\end{figure}
Deposition is performed inside a bell jar style reactor type B described in detail elsewhere \cite{gu_microwave_2012, hemawan_improved_2010, zuo_investigation_2008} and operated at 2.45 GHz.
After the substrate was loaded into the CVD reactor, the bell jar chamber is evacuated to a vacuum base pressure of $10^{-5}$ Torr.
Hydrogen and methane gas are flown in the chamber to build up pressure after the after-high vacuum was achieved.
The plasma is struck at 6 Torr with around 800 W to then build pressure up to the final operating pressure of 46 Torr under a power of 1 kW. 
This power is minimized to prevent as much deposition as possible during the ramp-up.
At the final pressure of the ramp-up, input power is increased to 2.7 kW. The ramp-up process takes around 2 minutes. To grow NCD and UNCD material, the operating pressure was chosen to be 46 Torr \cite{nikhar_dynamic_2020}.
Deposition flow rate was 200 sccm during the run cycle with 2-5\% of the mixture being methane and the rest being hydrogen gas. 
\\

\subsection{Measurements}
Substrate samples were cross sectioned by cleaving with a scalpel and imaged on a JEOL 7500F. A Horiba Raman Spectrometer was used to characterize films to confirm the nanodiamond nature of the resulting films. 
Methodology for interpreting the Raman information is from Ref.\cite{nikhar_dynamic_2020, knight_characterization_1989, birrell_interpretation_2005, williams_characterization_1989}.

\section{Experimental Results} \label{section:ExpRes}



\subsection{Experiment S2, S3, S4, and S5: Gas Content Sweep} \label{sectionSaturation}
\begin{figure}[ht!]
    \centering
    \includegraphics[width=1\linewidth]{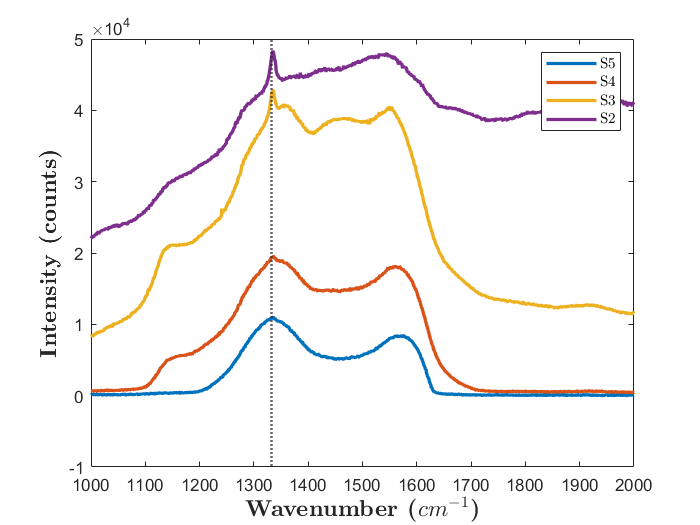}
    \caption{Raman spectra of the methane sweep samples (S2--S5). The vertical dashed line is located at 1332 $\mathrm{cm^{-1}}$, which is the wavenumber at which a diamond peak is expected.}
    \label{fig:Raman46Torr}
\end{figure}

Flat (no trenches) Si substrates 
of an area of $1\times 1$ cm$^2$ were used to find the transition point between NCD and UNCD of the reactor. 
Samples named S5, S4, S3, and S2 are the samples for 5\%, 4\%, 3\%, 2\% methane diluted in hydrogen gas, respectively. S5, S4, and S3 had deposition for 2 hours each and S2 had 4 hour deposition to allow more time for measurable amount of film growth. Raman spectra presented in Fig.\ref{fig:Raman46Torr}, first, confirms the strong 1332 cm$^{-1}$ diamond peak and, second, tracks NCD to UNCD progression as methane content was swept. In the remainder of this paper, the final process was chosen to be 5\% with main application for this technology being highly conductive and emitting nanostructured materials \cite{LANL0, LANL1, LANL2, LANL3}. 



\begin{figure}[ht!]
    \centering
    \includegraphics[width=1\linewidth]{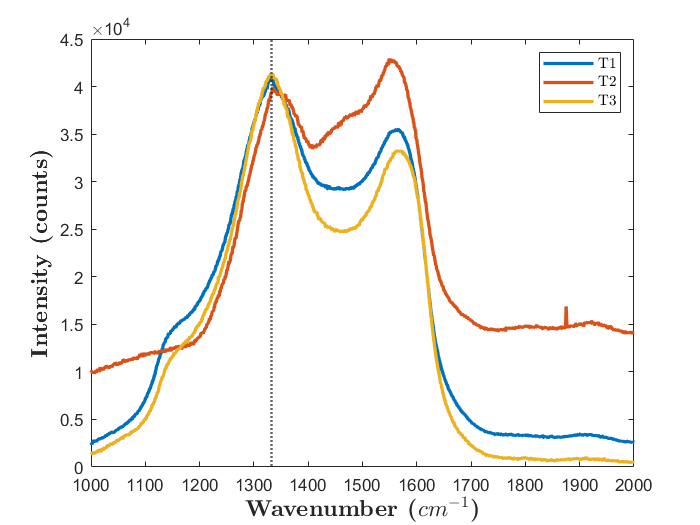}
    \caption{Raman spectra for trench sample films with a 1332 $\mathrm{cm^{-1}}$ reference dashed line. }
    \label{fig:RamanTrench}
\end{figure}

\subsection{Experiment T1: Growing in Trench} \label{sectionT1}
\begin{figure}[ht!]
    \centering
    \includegraphics[width=1\linewidth]{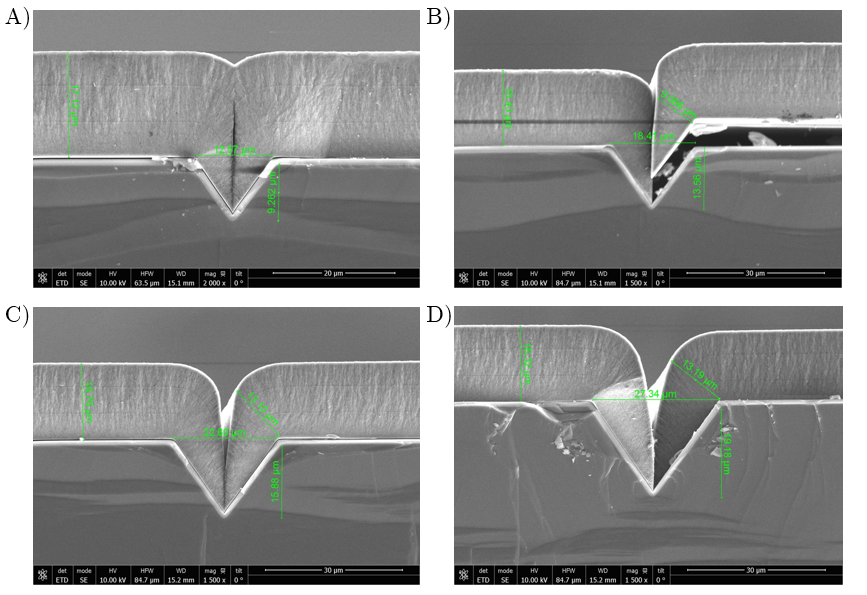}
    \caption{Images of film growth in different trench mouth openings: A) 15 $\mathrm{\mu m}$; B) 20 $\mathrm{\mu m}$; C) 25 $\mathrm{\mu m}$; and D) 30 $\mathrm{\mu m}$ opening.}
    \label{fig:SeamDifferentSize}
\end{figure}

In this experiment, one silicon wafer with different trenches had 3 consecutive deposition cycles of 10 hours each while remaining in the chamber under vacuum between depositions. 
The trenches had the same aspect ratio (controlled by intrinsic Si etching of the molds), but distinctly different trench mouth openings swept from 30 to 25, to 20, to 15 $\mathrm{\mu m}$. All samples demonstrated an identical growth rate quenching with the in-trench depth and, at sufficiently long growth times, void formation.


\subsection{Experiment T2: Growing in Different Trench Bottoms} \label{sectionT2}
\begin{figure}[ht!]
    \centering
    \includegraphics[width=1\linewidth]{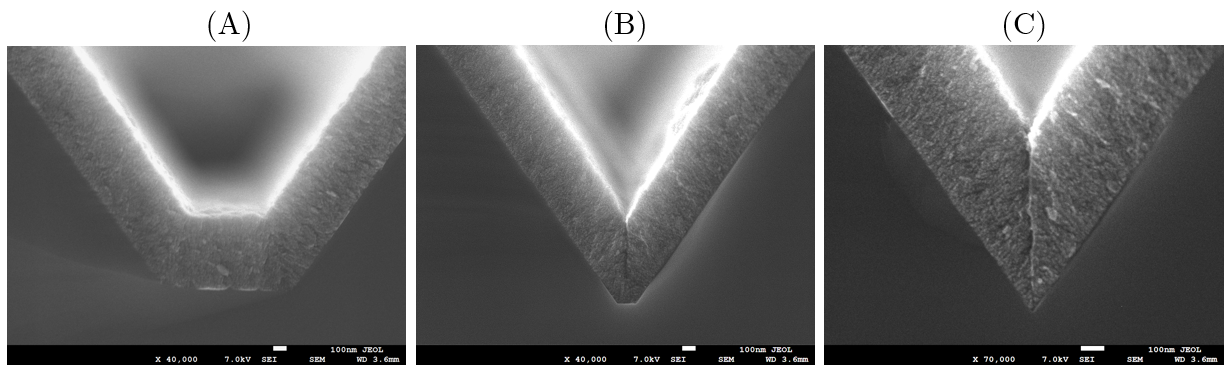}
    \caption{SEM image of film growth on experiment T2. (A) Film growth inside a trench with a bottom that is 1 $\mathrm{\mu m}$ wide. (B) Trench with a 100 nm wide bottom. (C) Trench with fine tip.}
    \label{fig:TipCompare}
\end{figure}

Deposition process was slightly different: 2 kW input power, 70 Torr, 5\% $\mathrm{CH_4}$/$\mathrm{H_2}$ for 1 hour. 
Substrate was taken out after 2 hours of cooling. 
Some of the trenches were not fully reacted with the potassium hydroxide solution in the wet etch step of the fabrication process; which is why Figure \ref{fig:TipCompare}A has a $1 \ \mu m$ wide bottom of the trench, \ref{fig:TipCompare}B bottom has a width of $100 \ \mathrm{nm}$, and \ref{fig:TipCompare}C has a fully reached trench that has a find tip bottom. 

\subsection{Experiment T3: Growing in Trench for Growth Rate Data} \label{sectionT3}
In making the sample for Figure \ref{fig:SeamDifferentSize}, it was noted that two thin boundary lines separating the layers could be be founded in the SEM of the cross-sectioned film. Those lines were likely some artifact from stopping and restarting the recipe in the machine. This means that while the growth rate can not be measured \emph{in situ}, but marker lines are visible in SEM that can measure the growth rate after completing all growths and upon taking the sample from the CVD reactor, as long as the amount of time per growth cycle is recorded.

This was used in experiment T3 to record growth measurements in multi-layered films to provide as much data as possible for modeling the growth behavior of the film.
T3 sample was deposited in 5-hour cycles being left in the vacuum chamber under vacuum to cool the chamber to room temperature at least 2 hours until the next cycle. 
The sample had 9 total 5-hour cycles. For convenience, T3 growth rate results are compiled in Table ~\ref{tab:TopTrenchGrowth}.

\begin{table}[!h]
    \centering
    \caption{Layer-by-layer thickness and deposition time for sample T3. The average growth rate is 0.366~$\mu\text{m}/{\text{hour}}$.}
    \label{tab:TopTrenchGrowth}
    \begin{tabular}{c|c|c}
        Layer & Growth ($\mu \text{m}$) & Time (hours)  \\
        \hline
        1 & 1.781 & 5 \\
        \hline
        2 & 1.781 & 5 \\
        \hline
        3 & 1.781 & 5 \\
        \hline
        4 & 1.688 & 5 \\
        \hline
        5 & 1.781 & 5 \\
        \hline
        6 & 1.875 & 5 \\
        \hline
        7 & 1.828 & 5 \\
        \hline
        8 & 1.875 & 5 \\
        \hline
        9 & 2.063 & 5 \\ \hline
    \end{tabular}
\end{table}

\begin{figure}[ht!]
    \centering
    \includegraphics[width=1\linewidth]{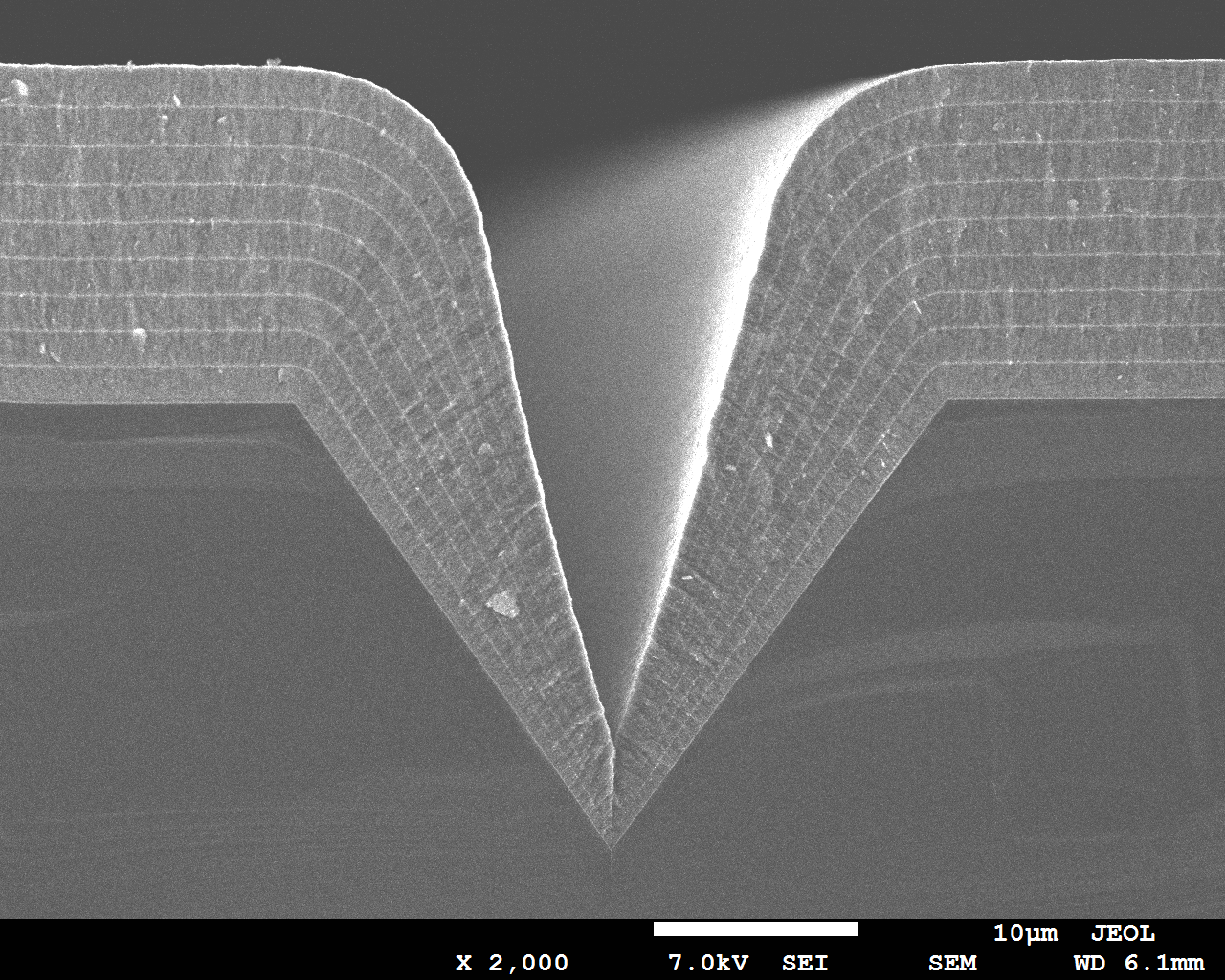}
    \caption{Cross section of film layers grown during experiment T3.}
    \label{fig:T3CrossSection}
\end{figure}


\subsection{Additional Experimental Observations}
Earlier work of growing diamond in inverse, pyramidal, molds goes back to Refs.~\cite{KangEtAlDiamondEmitter, jarvis2009development} where nanometer sharp field emitters where fabricated for high power microwave applications. It can be seen that at the time, UNCD deposition in pyramidal trench features was assumed to be conformal at uniform growth rate and that the UNCD layer just grows from the substrate naturally developing the pyramidal structure after the lift off.
The results summarized in Fig.\ref{fig:SeamDifferentSize} demonstrate that for all mouth openings, sidewall growth pinches off in the center of the trench no matter the size of the opening.
Fig.~\ref{fig:T3CrossSection}, showing 9 consecutive growths, demonstrates a finer resolved dynamics of the discovered growth rate dependence inside the trench. 
It appears that pinching occurs due the closure coming from overgrowth at the top of the trench, and does not originate from the seam formed at the bottom of the trench. 
In Ref.\cite{malakoutian_diamond_2025}, similar results are reported. 
In Ref.\cite{soleimanzadeh_seed_2021}, a similar issue is attempted to be resolved with additional forced seeding into the trench; creating more bonding sites for the film to form at the bottom of the trench. 

In experiment T2 (Fig.\ref{fig:TipCompare}), a few incomplete and sharp tips right next to each other under a uniform deposition process were found, where the size of the flat part of the bottom of the trench is 1 $\mu$m, 100 nm, and sharp enough ($<10$ nm) that the SEM could not find a width for the tip.
From inspecting Fig.\ref{fig:TipCompare},  there appears to be some critical size of the trench tip where the bottom of the trench is unable to compete with the growing sidewalls which leads to a completely vertical seam, best demonstrated in Fig.\ref{fig:SeamDifferentSize}B where two halves slipped against each other when stressed under cleavage.
This can be taken as a signal that the bottom can grew freely (without sidewalls impacting it, and at least for the duration the deposition took place) in duller/flatter trenches.
From comparing Fig.\ref{fig:TipCompare} B and C, there is reason to believe that given more time in deposition that the sidewalls could create a different seam formation that would lay higher once the duller bottom heal/converge back into more point-like bottom: the duller the original trench bottom the higher the seam forming point would appear. 
Altogether, it can be concluded that the UNCD film is able to grow from the bottom (hence, an absence of the seam in the film) as long as there is a surface where atomic hydrogen and methyl can attach in a balance.

%

\section{Modeling and Discussion}\label{modeling}

\subsection{Numerical Result for Growth Trench}
\label{subsec:NRGT}

\begin{figure}[ht!]
    \centering
    \includegraphics[width=0.8\linewidth]{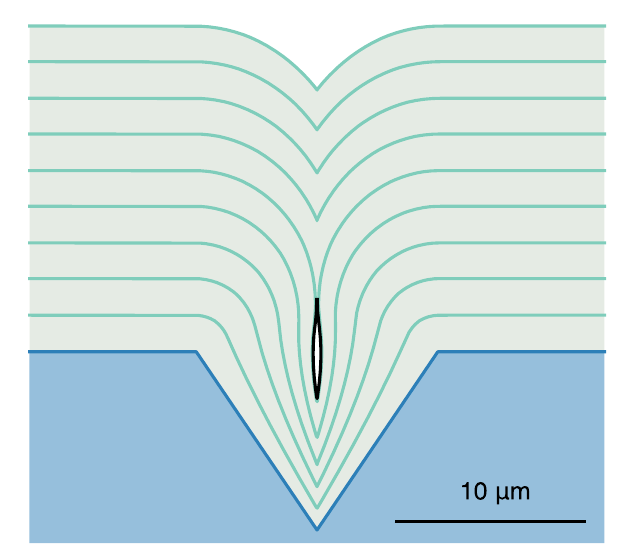}
    \caption{Moving boundary simulation result using the trench geometry of Fig.\ref{fig:SeamDifferentSize}A and Eq.\ref{eq:gr_ex}. The green lines represent diamond film profiles generated at equal growth time intervals. The black line represents the surface of an inclusion.}
    \label{fig:Stoffel_1}
\end{figure}

To explore the major possible mechanism for non-conformal growth and consequent void formation, a moving boundary simulation was conducted. Initially, the code for this numerical simulation \cite{Janssens_2025} was developed to estimate the effect of inter-surface diffusion on growth.  To evaluate the present case study, the code was further optimized and \textit{a growth species depletion hypothesis} was assumed. The latter was done by implementing the growth rate $G$ gradient
\begin{equation}
\frac{G}{G_0} = e^{p_0z},
\label{eq:gr_ex}
\end{equation}

\noindent
in which $p_0$ is a parameter, $G_0$ is the growth rate at the flat part of the film, and $z$ is the depth measured from the flat part of the film towards the bottom of the trench. The complete code is provided as Supplementary Material. By setting $p_0 = 0.12$, the immediate result was the formation of a void, as shown in Fig.~\ref{fig:Stoffel_1}, with a shape similar to the one in Fig.\ref{fig:SeamDifferentSize}A. From this result, it was concluded that the depletion hypothesis is a plausible explanation of the void formation effect discovered in our geometries. In what follows, an analytical chemical engineering model was developed and compared to the experimental observations.

\subsection{System Determination}

The characteristic length scale is important to determine 
behavior. 
This gas behavior describes how the gas flow interacts with the target substrate, which, in turn, determines the rate of gas precursor products reaching the surface of the substrate enabling film growth.
In most typical CVD settings, the characteristic length scale is chosen to be the substrate length/diameter \cite{goodwin_scaling_1993-2,angus_relationship_1995}. 
On a deeper level, the characteristic length is defined for any chemical reactor or engine as the volume of the system 
divided by cross sectional area of where the gas flows into the system \cite{SuttonBOOK}.

In the present case, the film growth in question is not the film across the entire substrate surface, but only the boundary inside the trench. 
Trench volume is the same function as a gas reactor chamber and the area of injection of the gas would be the area of the top of the trench recess (trench mouth opening). 
Trench length is 1 cm, the width of the top opening is 35 $\mu$m with a depth of 24 $\mu$m. 
The resulting characteristic length is,
\begin{equation}
L^*=\frac{V_{chamber}}{A_{injector}}=\frac{4.2\cdot 10^{-12}~\text{m}^3}{3.5\cdot 10^{-7}~\text{m}^2}= 12~\mu \text{m}
\end{equation}
\begin{equation}
    A_{trench} = 36~\mu\text{m} \cdot 1~ \text{cm} = 3.5\cdot10^{-7}~\text{m}^2
\end{equation}
\begin{equation}
    V_{trench} = 35~\mu \text{m} \cdot \frac{24~\mu \text{m} }{2} \cdot 1~\text{cm} = 4.2\cdot10^{-5}~\text{m}^3
\end{equation}

\subsection{Debye Length and Plasma}
The plasma model start with assumptions that are taken from \cite{PlasmaBOOK}:
\begin{enumerate}
\item Many charges occupy the radius of the Debye length. 
\item The charge lifetime is enough for the electromotive forces to act on them.
\item The system to model is much larger than the Debye length.
\end{enumerate}

From \cite{LiebermanBOOK}, the Debye length is 
\begin{equation}
    \lambda_{Debye} = \sqrt{\frac{\varepsilon_0 k_B T_e}{n_e q^2}}.\approx 740\sqrt{\frac{T_e}{n_e}}
\end{equation}
Per Refs.\cite{grotjohn_scaling_2005, grotjohn_electron_2000}, for approximately 40 Torr, plasma electron density $n_e$ was taken as $5\cdot 10^{11}~\text{cm}^3$ and electron temperature $T_e$ was taken as 14,400 K. This yields 
\begin{equation}
    \lambda_{Debye} = 740\cdot\sqrt{\frac{14,400 \text{K} \cdot 8.617 \cdot 10^{-5}~\frac{\text{eV}}{\text{K}}}{5\cdot10^{11}~\text{cm}^{-3}}}=12~\mu\text{m}.
\end{equation}

If the characteristic length is on the order of less than 5 Debye lengths, then plasma does not exist in the volume defined by that characteristic length. Hence, the growth in the trench must happen by a different means, unlike in the flat substrate case where plasma fluid couples to the surface, thereby enabling thin film formation. 


\subsection{Flow and Diffusion in the System}
The first important step is to find the mean free path $\lambda_{mfp}$ because that provides the reference scale for the gas flow. It is defined as

\begin{equation} \label{eq:MFP}
    \lambda_{mfp} = \frac{1}{\sqrt{2}\pi d^2n},
\end{equation}
where $d$ and $n$ are the kinetic diameter of the molecule and its volume concentration, respectively.

The mean free path is the average distance each particle in the gas travels before collision with another particle. 
Because the gas is under low pressures and high temperatures (compared to general chemistry conditions of atmospheric pressure and room temperature) ideal gas conditions will be assumed and then checked later. 
Solving for $\lambda_{mfp}$, the gas inside the chamber is approximated as a binary mixture of methane and hydrogen gas. 
Using the chart in \cite{grotjohn_scaling_2005} and taking a linear regression of the plot results in a gas temperature $T_g$ of 2,190~K at 46~Torr.
Knowing that the gas composition is 5\% methane and 95\% hydrogen, partial pressures of 307~Pa and 5,830~Pa are obtained, respectively. 
Concentration equations give
\begin{equation} \label{eq:MethaneConcentration}
    [CH_4]=\frac{P_{CH4}}{R\cdot T_g}=\frac{307~\text{Pa}}{8.3~ \frac{\text{J}}{\text{mol}\cdot \text{K}} \cdot 2,190~ \text{K}} = 0.017~\frac{\text{mol}}{\text{m}^3}
\end{equation}
and
\begin{equation} \label{eq:HydrogenConcentration}
    [H_2]=\frac{P_{H2}}{R\cdot T_g}=\frac{5830~\text{Pa}}{8.3 ~\frac{\text{J}}{\text{mol}\cdot \text{K}} \cdot 2,190~\text{K}} = 0.32~\frac{\text{mol}}{\text{m}^3}.
\end{equation}
With kinetic diameter information for hydrogen and methane sourced from Bird \cite{BirdBOOK}, Table E.1 of the Appendix, which is 0.2915~nm (for hydrogen) and 0.3780~nm (for methane), $\lambda_{mfp}$ methane is
\begin{equation}
\begin{split}
    \lambda_{mfp}^{CH4} & = \\
    &\frac{1}{\sqrt{2}\pi(0.3780~\text{nm})^2(0.017~\frac{\text{mol}}{\text{m}^3})(6.022\cdot10^{23}~\frac{1}{\text{mol}})} \\
    & = 154~\mu\text{m},
\end{split}
\end{equation}
and $\lambda_{mfp}$ for hydrogen is
\begin{equation}
\begin{split}
    \lambda_{mfp}^{H2} & = \\
    & \frac{1}{\sqrt{2}\pi(0.2915~\text{nm})^2(0.032~\frac{\text{mol}}{\text{m}^3})(6.022\cdot10^{23}~\frac{1}{\text{mol}})} \\
    & =14~\mu\text{m}.
\end{split}
\end{equation}

For the entire system, the mean free path is
\begin{equation}
\begin{split}
    \lambda_{mfp}^{tot} & = \bigg(\frac{x_{H2}}{\lambda_{mfp}^{H2}}+\frac{x_{CH4}}{\lambda_{mfp}^{CH4}}\bigg)^{-1} \\
    & = \bigg(\frac{0.95}{14~\mu\text{m}}+\frac{0.05}{154~\mu\text{m}}\bigg)^{-1}=14.66~\mu\text{m}.
\end{split}
\end{equation}

Finally, to check the assumption of ideal gas \cite{StruchBOOK}, we compare the ratio of the collisional diameter of the gas with the mean free path as
\begin{equation}
\begin{split}
    \frac{d}{\lambda_{mfp}^{tot}} & = \frac{0.2915~\text{nm} \cdot 0.95 + 0.05 \cdot 0.3780~\text{nm}}{14.66~\mu\text{m}} \\
    & = 2.0179\cdot10^{-5} << 1.
\end{split}
\end{equation}
Lastly, the Knudsen number is the ratio of the mean free path to the characteristic length. This information influences which diffusion regime will be used \cite{AngelBOOK, StruchBOOK} and this description is a critical piece to understanding how the gas interacts with the trench for non-uniform growth \cite{chandran_fabrication_2017}.
\begin{equation}
    Kn=\frac{\lambda_{mfp}^{tot}}{L^*}=\frac{14.66~\mu\text{m}}{12~\mu\text{m}}=1.22.
\end{equation}
One can infer from the latter computation that growth in the trench represents a transitional regime where gas flow and diffusion compete.




\subsection{Finding Concentrations of Gas Precursors}
For obtaining trench precursor concentration, it is assumed that the concentration of atomic hydrogen at the top of the trench is constant. The plasma is then modeled as a constant atomic hydrogen (H) and methyl radical ($\mathrm{CH_3}$) source. Hydrogen diffuses into the volume of the trench and the sidewalls act as boundaries.
The atomic hydrogen is assumed to activate a site and a $\mathrm{CH_3}$ precursor is required to transfer carbon to the film for growth to occur.
While it is certainly possible for gas species to meet the boundary and not react and bounce to the other side of the trench, we assume that the reverse will also occur just as frequently and use symmetry to model one side of the trench independently from the other. [Indeed, for all trench growth samples, we can observe how the growth of the film propagates from the sidewall until two opposing sidewall portions meet and halt growth.]
Precursors being emitted back from the boundary into the gas phase is several orders of magnitude lower in terms of rates \cite{goodwin_scaling_1993-1}: $10^4$ versus the typical $10^{12}$ to $10^{13}$, as measured in $\frac{\text{cm}^3}{\text{mol} \cdot \text{s}}$. Hence, this effect is neglected. 
 
According to Eqs.~\ref{eq:MethaneConcentration} and \ref{eq:HydrogenConcentration}, the total concentration at the top of the trench is 0.337 $\frac{\text{mol}}{\text{m}^3}$. According to \cite{grotjohn_scaling_2005}, the atomic hydrogen content for the same reactor is measured to be around 0.819\% of the molar percent of the gas in the chamber. The atomic hydrogen concentration at the top of the trench is then
\begin{equation}
    C_{0,H} = 0.337~\frac{\text{mol}}{\text{m}^3} \cdot 0.819\% = 0.28~\frac{\text{mol}}{\text{m}^3}.
\end{equation}

The Goodwin growth model uses only $\mathrm{CH_3}$ for film growth. $\mathrm{CH_3}$ concentration for the top of the trench will be sourced from a conversion chart for the same diamond reactor in \cite{ButlerCHP}.
Given that the temperature for the system from \cite{grotjohn_scaling_2005} is 2186 Kelvin, the $\mathrm{CH_3}$ concentration from the chart is that the mole fraction is around $5.5\cdot10^{-6}$.

\subsection{Gas Transport Model}
\begin{figure}[ht!]
    \centering
    \includegraphics[width=0.8\linewidth]{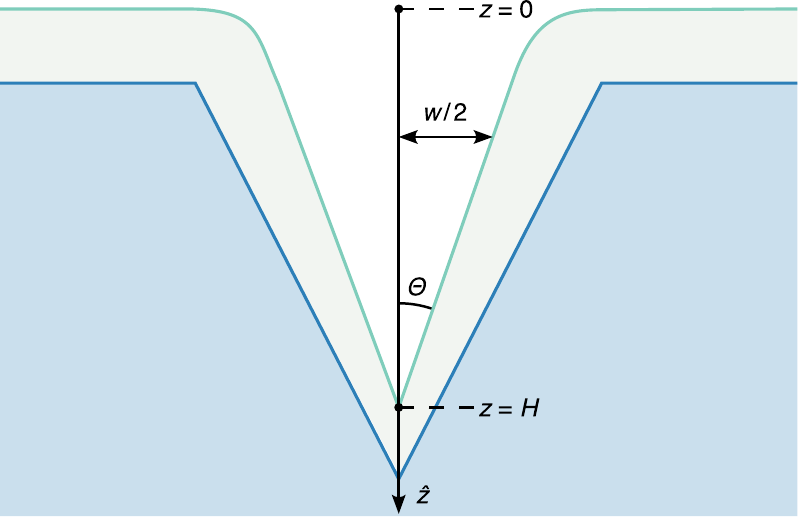}
    \caption{Diagram of a trench with film used for the gas transport model. The $z$-axis is denoted by $\hat{z}$ and the origin of $\hat{z}$ is at the height of the horizontal portions of the film. The value of $z$ at the bottom of the trench coincides with that of $H$ and width $w$ varies with $z$. Quantity $\theta$ is half the angle of the trench opening.}
    \label{fig:diffDiagram}
\end{figure}

Once the initial concentration at $z$=0 is defined, the flow of molecules into the trench, represented by the mole flow rate $N$, can be established using the conservation of the flow of moles. A trench with diamond film and the direction of the $z$-axis is schematically depicted in Fig.~\ref{fig:diffDiagram}.
The conservation equation reads 
\begin{equation}
\begin{split}
    & N|_z - N|_{z+\Delta z} -\\
    & - [\mathrm{moles\ consumed\ at\ the\ trench\ walls}] = 0
\end{split}
\label{eq:conserv}
\end{equation}
Dividing this equation by $\Delta z$ and taking the limit of the equation as $\Delta z \rightarrow 0$, relation
\begin{equation} \label{setupGovern}
    -\frac{d}{dz}N-[\mathrm{Wall\ Consumption \ for \ }dz] = 0
\end{equation}
is found. Molecular flow is further defined as the product of the molecular flux through a cross section area $N=J\cdot A$, where $J$ is set through Fick's first law as
\begin{equation} \label{Ficks1law}
    J=-D_{eff}\frac{dC}{dz}.
\end{equation}
As estimated above, the Knudsen number suggests the transitional regime, meaning cross over between continuum ($D_{cont}$) and Knudsen ($D_K$) transport. Therefore, $D_{eff}$ is calculated using the Bosanquet rule as \cite{AngelBOOK}
\begin{equation} \label{diffeff}
    \frac{1}{D_{eff}}=\frac{1}{D_{cont}}+\frac{1}{D_{K}},
\end{equation}
where $D_{cont} = \frac{1}{3}\lambda_{mfp}^{tot} v$ and $D_K(z)=\frac{1}{3}w(z)v$. The cross-sectional area $A$ of the trench depends on the mouth opening $w(z)$ as $A=w(z)L$ where $L$ is the trench length. The mouth opening $w(z)$ scales as
\begin{equation} \label{AreaEQ}
    w(z) = w_0\bigg(1-\frac{z}{H}\bigg),
\end{equation}
where $w_0$ is $w$ at $z$=0 and $H$ is the maximum depth/height of the trench.

The concentration depletion with $z$ is driven by the species consumed at the trench walls. The wall consumption term can be expressed as the effective area $dA_s$ of the walls over the distance $dz$ multiplied by the surface reaction rate $k_s$ at the walls and the concentration $C$ of the gas:
\begin{equation} \label{WallTerm}
    [\mathrm{Wall\ Consumption \ for \ }dz] = dA_s \cdot k_s \cdot C.
\end{equation}\\
This wall area element is
\begin{equation} \label{WallArea}
    dA_s = \frac{2L}{\cos{\theta}} dz
\end{equation}
The factor of 2 accounts for both walls of the trench. The cosine term is used to factor in the angle of the trench. Angle 
$\theta$ is defined as the half angle of the trench opening.

Combining Eqs.\ref{setupGovern}, \ref{Ficks1law}, \ref{AreaEQ}, and \ref{WallTerm} produces
\begin{equation}\label{before}
    -\frac{d}{dz}\bigg[w_0\bigg(1-\frac{z}{H}\bigg) L\bigg(-D_{cont}\frac{dC}{dz}\bigg)\bigg]-\frac{dA_s k_s C}{dz} = 0.
\end{equation}
Taking Eq.\ref{WallArea} and dropping $L$, Eq.\ref{before} becomes
\begin{equation}\label{before2}
    D_{cont}w_0\frac{d}{dz}\bigg[\bigg(1-\frac{z}{H} \bigg)\bigg(\frac{dC}{dz}\bigg)\bigg]-\bigg(\frac{2}{\cos{\theta}}\bigg) k_s C = 0.
\end{equation}
It is noted here that the effective diffusion is dominated by the continuum diffusion. If the width of the top opening of the trench is used for estimation, then $D_K$ for CH$_3$ is approximately $~9\cdot 10^{3}~\frac{\text{m}^2}{\text{s}}$, CH$_3$ continuum diffusion is around $2.5\cdot 10^{-3}~\frac{\text{m}^2}{\text{s}}$, and $D_{eff}$ is $2.5\cdot 10^{-3}~\frac{\text{m}^2}{\text{s}}$. This is similar for atomic hydrogen: $D_K$ is about $3.4\cdot 10^{4}~\frac{\text{m}^2}{\text{s}}$, while $D_{cont}$ is approximately $~8\cdot 10^{-2}~\frac{\text{m}^2}{\text{s}}$. This causes $D_{eff}$ to be $~8\cdot 10^{-2}~\frac{\text{m}^2}{\text{s}}$. Therefore, effective diffusion can be approximated by continuum diffusion.

By applying the chain rule and
performing a change of variables as
\begin{align}
\bar{z} &= \frac{z}{H}, \\
\frac{dC}{dz} &= \frac{1}{H}\frac{dC}{d\bar{z}}, \quad \text{and} \\ 
\frac{d^2C}{dz^2} &= \frac{1}{H^2}\frac{d^2C}{d\bar{z}^2},
\end{align}
Eq.\ref{before2} becomes
\begin{equation}
    (1-\bar{z})\bigg[\frac{1}{H^2}\frac{d^2C}{d\bar{z}^2}\bigg]-\frac{1}{H}\bigg[\frac{1}{H}\frac{dC}{d\bar{z}}\bigg]-\frac{2k_s}{D_{cont}w_0\cos{\theta}}C=0
\end{equation}
or
\begin{equation}
    (1-\bar{z})\frac{d^2C}{d\bar{z}^2}-\frac{dC}{d\bar{z}}-\frac{2k_sH^2}{D_{cont}w_0\cos{\theta}}C=0.
    \label{eq:diff_gov_1}
\end{equation}
The multiplier in front of the third term is the square of Thiele modulus $\Phi$, so that
\begin{equation}
    \Phi = H \sqrt{\frac{2k_s}{D_{cont}w_0\cos{\theta}}}.
\end{equation}
This modulus depends on feature geometry, precursor transport, and reactivity. 
The reaction rate $k_s$, taken from \cite{AngelBOOK}, is
\begin{equation}
    k_s = \frac{1}{4}\gamma v.
\end{equation}
Here, the mean velocity $v$ is defined as \cite{BirdBOOK}
\begin{equation}
\begin{split}
    v & = \sqrt{\frac{8\cdot R\cdot T_{s}}{\pi M}}.
\end{split}
\label{velocity}
\end{equation}

\begin{figure}
    \centering
    \includegraphics[width=1\linewidth]{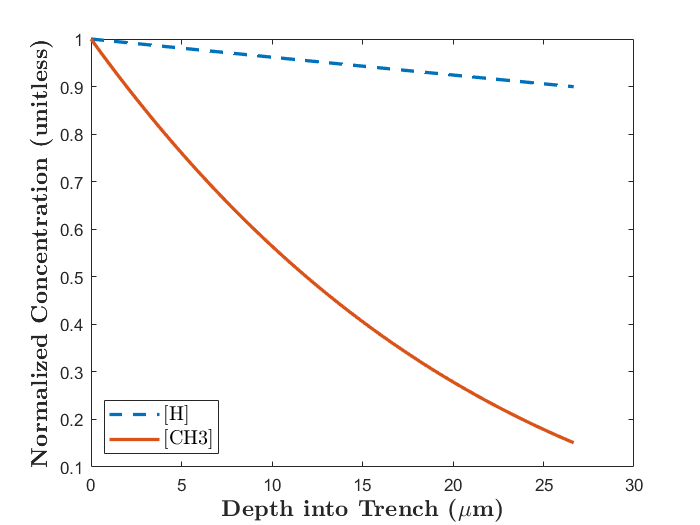}
    \caption{Diffusion of atomic hydrogen and $\mathrm{CH_3}$ into the trench.}
    \label{fig:HnCH3Diffusion}
\end{figure}

For solving Eq.\ref{eq:diff_gov_1},
we again perform a change of variables such that $\zeta = 1 - \bar{z}$, which means that 
\begin{equation}
\frac{d\zeta}{dy}=-\frac{d\bar{z}}{dy}.
\end{equation}
For the trench opening, $\bar{z}=0$ and $\zeta=1$; and for the trench tip, $\bar{z}=1$ and $\zeta=0$.
Chain rule definitions are 
\begin{align}
\frac{dC}{d\bar{z}} &=-\frac{dC}{d\zeta} \quad \text{and} \\
\frac{d^2C}{d\bar{z}^2} &=\frac{d^2C}{d\zeta^2}.
\end{align}
Then, the governing equation takes the form
\begin{equation}
\zeta\frac{d^2C}{d\zeta^2}+\frac{dC}{d\zeta}-\Phi^2C=0,
\end{equation}
for which the general solution is a combination of modified zeroth order Bessel functions:
\begin{equation}    C(\zeta)=c_1I_0(2\Phi\sqrt{\zeta})+c_2K_0(2\Phi\sqrt{\zeta})
\end{equation}
or, putting back into terms of $\bar{z}$,
\begin{equation}
C(\bar{z})=c_1I_0(2\Phi\sqrt{1-\bar{z}})+c_2K_0(2\Phi\sqrt{1-\bar{z}}).
\end{equation}
Taking that $C(0)=C_0$ for the trench top (assuming that the plasma is creating a constant concentration of precursors that enter the trench), it yields
\begin{align}
    C(0) &=c_1I_0(2\Phi\sqrt{1-0})+c_2K_0(2\Phi\sqrt{1-0})\\
    &=c_1I_0(2\Phi)+c_2K_0(2\Phi).
\end{align}
Taking $C(1)=0$ at the bottom where the gas must choke off at the smallest tip (there exists a point where that cross sectional area is too small for the gas molecules to flow through), it yields
\begin{equation}
    \lim_{\bar{z}\to1}\ C(\bar{z})=c_1I_0(2\Phi\sqrt{1-\bar{z}})+c_2K_0(2\Phi\sqrt{1-\bar{z}}).
\end{equation}
For the modified Bessel functions, $I_0(0)=1$ and $K_0(0)\rightarrow \infty$, therefore, $c_2=0$. It yields
\begin{equation}
    C_0 = c_1I_0(2\Phi),
\end{equation}
or
\begin{equation}
    c_1=\frac{C_0}{I_0(2\Phi)},
\end{equation}
making the solution to take form
\begin{equation}
    C(\bar{z})=C_0\frac{I_0(2\Phi\sqrt{1-\bar{z}})}{I_0(2\Phi)}.
\end{equation}
In terms of actual geometry, it reads
\begin{equation}
    C(z)=C_0 \frac{I_0\bigg(2\Phi\sqrt{1-\frac{z}{H}}\bigg)}{I_0(2\Phi)}.
    \label{eq:gov_geo}
\end{equation}
This is the governing equation to describe the diffusion of both the atomic hydrogen and the precursor of $\mathrm{CH_3}$.  The shape function for the diffusion of the initial concentrations of atomic hydrogen and $\mathrm{CH_3}$ is given in Figure~\ref{fig:HnCH3Diffusion}.

\subsection{Adjusting Trench Opening and Depth for Each Time Step}
Trench opening ($w$) and depth ($H$) change over time from the film deposition. The time step will be set to 5 hours for each line formation in experiment T3 (Fig. \ref{fig:T3CrossSection}). Width and depth of the trench will be solved inductively in time; denoted with $t$ for current time step and $t+\Delta t$ for the next time step. The trench width is adjusted by 
\begin{equation}
    w_{0,t + \Delta t} = w_{0,t} - G_{t}\cos{\theta_t}.
\end{equation}
And the trench depth adjustment equation is 
\begin{equation}
    H_{t + \Delta t} = H_{t} + (G_{t}|_{z=0} - G_{t}|_{z=H_t}) \sin{\theta_t}.
\end{equation}
With $\theta_t$ as the half angle for the whole trench which is 
\begin{equation}
    \theta_t = \arctan{\bigg( \frac{w_{0,t}}{2 H_t} \bigg)}.
\end{equation}
The total deposition over the time step of $\Delta t$ is represented by $G_t$ which is $G_t=G\cdot t$.


\subsection{Surface Kinetics and Morphology}
As mentioned in Section \ref{Intro}, grain size is important for diamond films because grain size changes the $sp^3$ to $sp^2$ ratio of carbon bonds in the film that tune the film's material properties \cite{nikhar_dynamic_2020} which are a combination of contributions of properties from diamond and non-diamond forms of carbon (i.e. graphite and amorphous carbon variants) based on the amount each form of carbon is present. 
All of this morphology is determined by the kinetics of the chemistry between the gas and the substrate/film.
In the previous section, the gas diffusion model was proposed, but now the goal is to properly model the reaction at the boundary between that diffusing gas and the film.


The first factor is to interpret the SEM images of the diamond films to understand the crystal morphology.
Reference \cite{knight_characterization_1989} demonstrates that with increasing temperature, diamond deposition changes morphology from faceted diamond cubic structures to more ``cauliflower'' structures as the grain size decreases for the diamond crystals that form.
This change in morphology is consistent with other cubic crystal structures. Reference \cite{wang_pyrite_1996} reports for pyrite (cubic unit cell) a morphology ranging from large cubic facets to spheres that are composed of small grain crystals.
All SEM images in Section \ref{section:ExpRes} show no large faceted crystal formation, but rather UNCD grains that comprise a freeform film structure associated with cauliflower like growth.

Next, Raman spectroscopy from \ref{sectionSaturation} offers information to the bond arrangement of the film. 
Typically, for high-purity $sp^3$ content films, Raman will display a sharp peak at 1332 $\mathrm{cm^{-1}}$ \cite{knight_characterization_1989}.
Increasing $sp^2$ content will result in a peak present at 1332 $\mathrm{cm^{-1}}$ with growing G peak.
When the grain size gets even smaller, the 1332 $\mathrm{cm^{-1}}$ will move towards 1345 $\mathrm{cm^{-1}}$ while still being close to 1332 $\mathrm{cm^{-1}}$ while the peak starts to widen, indicating that the desorption of non-diamond carbon back into the gas phase is no longer occurring \cite{chandran_fabrication_2017, williams_characterization_1989}.
In Fig.\ref{fig:Raman46Torr}, the transition from 3\% to 4\% methane illustrates this morphology shift which indicates that there is a high amount of $sp^2$ and $sp^3$ carbon together in the film.
These Raman measurements are made are limited to being performed on the top surface of the sample.
To make an attempt to check if the morphology of the film changes with depth, a simple check of the mean free path of atomic hydrogen is made to see if atomic hydrogen is depleting significantly inside the trench. 
Eq.\ref{eq:MFP} for atomic hydrogen gives that the mean free path is around 51 $\mu$m.
Since atomic hydrogen mean free path is larger than the depth of the trench, it can be safely assumed that atomic hydrogen is reaching all points of the trench surface roughly equal (as shown in Fig. \ref{fig:HnCH3Diffusion}) and that film morphology is roughly the same everywhere.

Therefore, diamond surface chemistry for the trench growth model will use a modified form of the Goodwin model \cite{goodwin_scaling_1993-1}. 
The only change is to remove the desorption rate from the equation to account for the change from faceted diamond growth to the small grain size diamond growth, which will be (using the same notation as in Ref.\cite{goodwin_scaling_1993-1})
\begin{equation}
    \frac{d[C_dA]}{dt} = k_a[C_nH_m][C_d^*] - k_i[C_dA][H].
\end{equation}
This turns the growth rate equation into
\begin{equation}
    G \ \bigg[ \frac{\mathrm{\mu m}}{\mathrm{hour}} \bigg]=\Gamma \, C_{CH3} \bigg[ \frac{\mathrm{mol}}{\mathrm{cm^3}} \bigg],
    \label{eq:gr}
\end{equation}
in which the value of growth rate factor $\Gamma$ is listed in Table~\ref{megatable} and $C_{CH3}$ refers to the CH$_3$ concentration, which can be computed with Eq.\ref{eq:gov_geo}.

Atomic hydrogen becomes a zeroth order reactant and methyl radical is a first order reactant to the diamond film. 
This is corroborated by the result shown in Fig.\ref{fig:HnCH3Diffusion}: the atomic hydrogen does not significantly decrease over the depth of the trench whereas $\mathrm{CH_3}$ decreases by over 80\%.
This determination is not new and has also been done in \cite{kondoh_surface_1993}; this section serves as a means to explain when this change in the kinetic model is appropriate.

\begin{table*}
\caption{Summary of all the values used that occur in this work.}\label{megatable}
\begin{tabular}{c|c|c|c|c}
     \toprule
        \textbf{Name} & \textbf{Symbol} & {\textbf{Value}} & \textbf{Units} & \textbf{Source}\\
        \hline
        Boltzmann Constant & $k_B$ & 8.617$\cdot 10^{-5}$ & eV/K & \\
        CH$_3$ Collisional Diameter & $d_{CH3}$  & 3.08$\cdot 10^{-10}$ & m & \cite{BohrPaper}\\
        CH$_3$ Continuum Diffusion & $D_{CH3,Cont}$ & 0.0025 & m\textsuperscript{2}/s &  \\
        CH$_3$ Effective Diffusion & $D_{CH3,eff}$ & 0.0025 & m\textsuperscript{2}/s &  \\
        CH$_3$ Mean Free Path & $\lambda_{CH3}$ & 6.0286$\cdot 10^{-6}$ & m & \\
        CH$_3$ Mole Fraction: Top Trench & $x_{CH3}$ & 1.85$\cdot 10^{-6}$ & NA & \cite{ButlerCHP}  \\
        CH$_3$ Surface Reaction Rate & $k_{CH3}$ & 97.6189 & molecules/(m$^2$ s) &\\
        CH$_3$ Thiele Modulus & $\Phi_{CH3}$ & 1.1889 & NA &  \\
        CH$_3$ Top Concentration & $C_{0,CH3}$ & 1.85$\cdot 10^{-6}$ & mol/m\textsuperscript{3} & \\
        CH$_3$ velocity & $v_{CH3}$ & 1,259.6 & m/s & \\
        CH$_3$ Molar Mass & $M_{CH3}$ & 15.04 & g/mol & \cite{BirdBOOK} \\
        CH$_3$ Reaction Probability & $\gamma_{CH3}$ & 0.3 & NA & \cite{goodwin_scaling_1993-1} \\
        CH$_4$ collision diameter & $d_{CH4}$ & 0.378 & nm & \cite{BirdBOOK} \\
        CH$_4$ mole fraction & $x_{CH4}$ & 0.05 & NA  & \\
        Characteristic Length & $L^*$ & 12 & $\mathrm{\mu m}$ &  \\
        Concentration CH$_4$ & $[CH_4]$ & 0.017 & mol/m\textsuperscript{3} & \\
        Concentration Gas & C & 0.337 & mol/m\textsuperscript{3} & \\
        Concentration H$_2$ & $[H_2]$ & 0.32 & mol/m\textsuperscript{3} & \\
        Debye Length & $\lambda_{Debye}$ & 12 & $\mathrm{\mu m}$ & \\
        Electron Density & $n_e$ & 5$\cdot 10^{11}$ & cm\textsuperscript{-3} & \cite{grotjohn_electron_2000} \\
        Electron Temperature & $T_e$ & 14,400 & K & \cite{grotjohn_scaling_2005}\\
        Gas Chamber Volume & $V_{Chamber}$ & 4.2$\cdot 10^{-12}$ & m\textsuperscript{3} & \\ 
        Gas Temperature & $T_g$ & 2,190 & K & \cite{grotjohn_scaling_2005}\\
        H Collisional Diameter & $d_{H}$ & 1.06$\cdot 10^{-10}$ & m & \cite{BohrPaper} \\
        H Effective Diffusion & $D_{H,eff}$ & 0.0825 & m\textsuperscript{2}/s & \\
        H Mean Free Path & $\lambda_H$ & 5.09$\cdot 10^{-5}$ & m & \\
        H Mole Fraction: Top Trench & $x_H$ & 0.00819 & NA & \cite{grotjohn_scaling_2005} \\
        H Surface Reaction Rate & $k_{H}$ & 121.637 & molecules/(m$^2$ s) & \\
        H Thiele Modulus & $\Phi_{H}$ & 0.2324 & NA & \\
        H Top Concentration & $C_{0,H}$ & 0.0028 & mol/m\textsuperscript{3} & \\
        H velocity & $v_H$ & 4,866 & m/s & \\
        H Molar Mass & $M_H$ & 1.008 & g/mol & \\
        H Reaction Probability & $\gamma_H$ & 0.1 & NA & \cite{goodwin_scaling_1993-1} \\
        H$_2$ collisional diameter & $d_{H2}$ & 0.2915 & nm & \cite{BirdBOOK} \\
        H$_2$ mole fraction & $x_{H2}$ & 0.95 & NA & \\
        Knudsen Number & $Kn$ & 1.25 & NA & \\
        Mean Free Path CH$_4$ & $\lambda_{CH4}$ & 154 & $\mathrm{\mu m}$ & \\
        Mean Free Path H$_2$ & $\lambda_{H2}$ & 14 & $\mathrm{\mu m}$ & \\
        Mean Free Path for System & $\lambda_{sys}$ & 14.66 & $\mathrm{\mu m}$ & \\
        Partial Pressure CH$_4$ & $p_{CH4}$ & 0.017 & mol/m\textsuperscript{3} & \\
        Partial Pressure H$_2$ & $p_{H2}$ & 0.32 & mol/m\textsuperscript{3} & \\
        Pressure for System & $P$ & 46 & Torr & \\
        Reaction Rate H & $k_H$ & 5$\cdot 10^{11}$ & cm\textsuperscript{3}/(mol s) & \cite{goodwin_scaling_1993-1} \\
        Steady State Radical Fraction & $f^*$ & 0.0476 & NA & \\
        Substrate Temperature & $T_s$ & 1,129 & K & \\
        Trench Area & $A_{Trench}$ & 3.5$\cdot 10^{-7}$ & m\textsuperscript{2} & \\
        Growth rate factor & $\Gamma$ & 1.8$\cdot 10^{11}$ & $\mu$m cm$^3$/(hour mol) & \cite{goodwin_scaling_1993-1}\\
        \hline
\end{tabular}
\end{table*}

\subsection{Comparison to Experiment}
\subsubsection{Trench walls}
\begin{figure}
    \centering
    \includegraphics[width=1\linewidth]{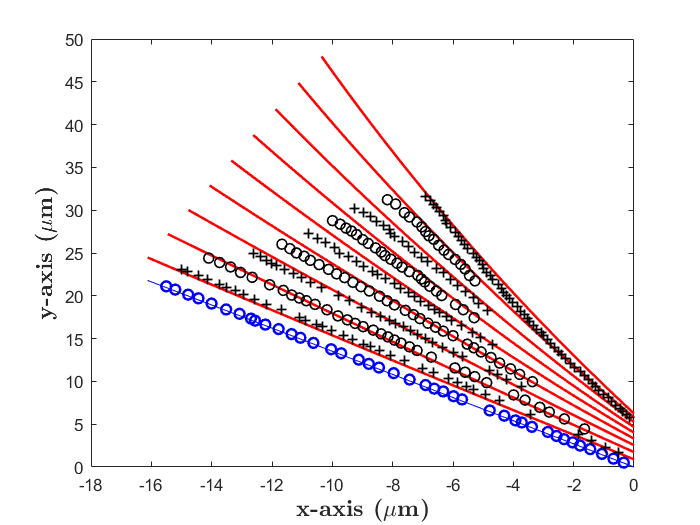}
    \caption{Plot of the model against ImageJ data points. The boundary between the silicon and diamond film is colored blue. Red lines are the model growth projections for 5, 10, 15, 20, 25, 30, 35, 40, and 45 hours. Crosses and circles are measured ImageJ data of sample T3. Crosses and circles are alternating to make each layer for 5, 10, 15, 20, 25, 30, 35, 40, and 45 hour deposition to be distinguishable from each other at a glance.}
    \label{fig:placeholder}
\end{figure}

The equations in Section~\ref{modeling}F were solved together with the values of all of the important parameters described above and, for convenience, summarized in Table~\ref{megatable}. The finalized computational results were compared exactly against the growth lines obtained in the experiment; all presented in Fig.\ref{fig:placeholder}.

To extract the numerical growth data from the layer lines in Fig.\ref{fig:T3CrossSection}, the image was processed by ImageJ. 
The ImageJ scalebar was adjusted against the given SEM scale bar. 
Multiple Point tool was used to create points for each layer that was visible in the layer stack. 
Position data for all the points in this layer was then exported into a comma separate version file for MATLAB to import.
MATLAB imports the data, separates the layers into a matrix, separates the points for the right side of the trench of each layer into a matrix, and reconstructs lines through linear regression. 
Then for each spatial point along the trench side, the software constructs a line normal to the line that is the boundary between the substrate and the diamond, finds the points of cross over between each diamond layer line with that perpendicular line and finds the distance to reconstruct the local growth rate at each point along the trench sidewall. To additionally calibrate the accuracy of the ImageJ measurements, there was a separate image taken of the bottom of the trench with multiple measurements that was made in the software of the JEOL 7500F. 
This image was then uploaded into ImageJ, the line tool was used to measure the pixels in the scale bar, then the scale was changed in the analysis settings of ImageJ, and then the coordinates were measured between the points and the distance was compared to the SEM measurements. 
Two measurements from ImageJ came out to be 3.18 $\mu$m and 3.28 $\mu$m which corresponded to SEM measurements of 3.19 $\mu$m and 3.28 $\mu$m. 
Both measurements have an error of 0.3\% and 0.6\%.

Lastly, the digitized experimental growth data points were directly superimposed with the analytically computed growth lines (left side of the trench is used, assuming the growth symmetry and independence between the left and right side of the V-trench). With minor deviations, one can see an excellent match between the experiment and analytical growth model, where model does not have any free parameters (with equations explicitly written out and values tabulated in Table~\ref{megatable}).

\begin{figure}
    \centering
    \includegraphics[width=0.8\linewidth]{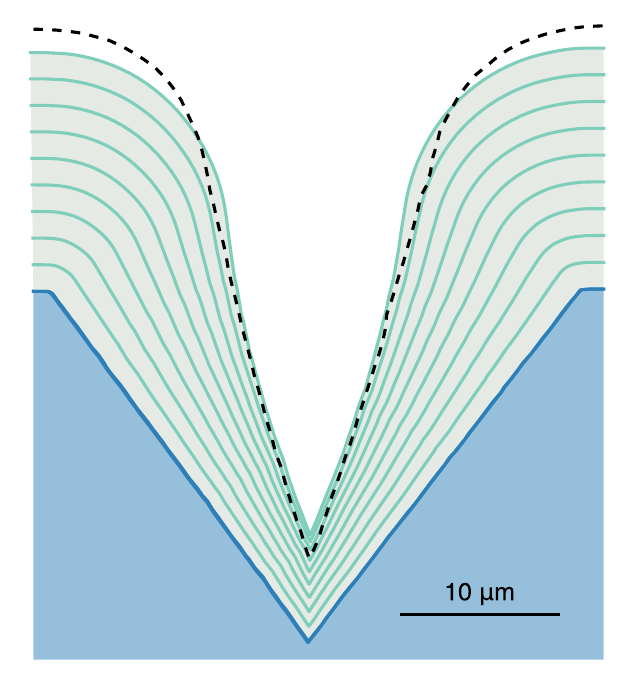}
    \caption{The green lines are diamond film profiles that were simulated starting from the trench profile of sample T3. The profiles were generated at equal deposition time intervals relative to a total deposition time of 45 hours. The black dashed line represents the final diamond film profile obtained from experiments after 45 hours of deposition. The red dotted line is a best-fitting simulated film profile in which the growth rate at the top of the trench and the ratio $\gamma_{CH3}/\lambda_{CH3}$ are the fitting parameters.}
    \label{fig:Stoffel_2}
\end{figure}
\subsubsection{Whole trench}
We also conducted a moving boundary simulation for the whole trench starting from the silicon--diamond interface (ImageJ data, sample T3), which was represented by a chain of nodes. In the simulation, the distance between subsequent nodes was taken to be less than $0.1~\mathrm{\mu m}$, as obtained by remeshing the experimental data. At each node, the growth rate was computed with Eq.\ref{eq:gr}, in which $C_{CH3}$ was computed with Eq.\ref{eq:gov_geo}. In the latter relation, the value of $C_{0,CH3}$ was taken from Table~\ref{megatable} and $\Phi$ took the form
\begin{equation}
\Phi_t = H_t \sqrt{\frac{3 \gamma_{CH3}}{2 \lambda_{CH3} w_{0,t} \cos{\theta_t}}}.
\label{eq:theta_t}
\end{equation}
The values of $\gamma_{CH3}$ and $\lambda_{CH3}$ were also taken from Table~\ref{megatable}.
The trench height $H_t$ was taken as the $z_t$-distance between the lowest and the highest node. The width $w_{0,t}$ and the angle $\theta_t$ were geometrically obtained using a node located closest to the bottom of the trench and a node with a value of $z_t$ close to $H_t/2$. The simulation time was less than 5~s using an Apple M5 chip and 24 GB of memory. The complete code, required software packages, and experimental data for successfully reproducing the simulation is provided as Supplementary Material.

The result of the moving boundary simulation is shown in Figure~\ref{fig:Stoffel_2}. The green lines represent the diamond surface at equally spaced deposition time intervals. The black dashed curve represents the final diamond film surface from the experiments. The results show that growth over the whole trench can be captured by the model described in this work.

With the relations provided in this work, a best-fitting simulated film profile was obtained using only two fitting parameters. The first fitting parameter $p_1$ occurs in Eq.(\ref{eq:theta_t}) as
\begin{equation}
\Phi_t = H_t \sqrt{\frac{3 p_1}{2 w_{0,t} \cos{\theta_t}}}
\label{eq:theta_t_p1}
\end{equation}
and represents $\gamma_{CH3}/\lambda_{CH3}$. The smaller this ratio, the more conformal film growth will be.
The second fitting parameter $p_2$ occurs by combining Eq.(\ref{eq:gr}) and Eq.(\ref{eq:gov_geo}) as
\begin{equation}
G = p_2 \frac{I_0\bigg(2\Phi\sqrt{1-\frac{z}{H}}\bigg)}{I_0(2\Phi)}
\end{equation}
and represents $\Gamma \, C_{0,CH3}$, which is the growth rate at the top of the trench. 
The first simulation was identical to the one discussed earlier. The similarity between the simulated profile and the experimental profile was measured using 100 nodes for each profile. Based on this information, the parameters were tuned. To obtain a best fit, the whole procedure was performed iteratively with the Nelder-Mead method. With the same hardware as mentioned above, the procedure took less than 2 min. More information on the procedure is documented in the work of \citet{Janssens_2025}, and all necessary files to perform the simulation are provided as Supplementary Material.

The simulated film profile obtained by the two-parameter fitting procedure is depicted by the red dotted line in Figure~\ref{fig:Stoffel_2}. The value of $p_1$ computed by $\gamma_{CH3}/\lambda_{CH3}$ is $0.050~\mu\text{m}^{-1}$, while that obtained by fitting is $0.058~\mu\text{m}^{-1}$. The value of $p_2$ computed by $\Gamma \, C_{0,CH3}$ is $0.33~\mu\text{m}/\text{hour}$, while that obtained by fitting is $0.36~\mu\text{m}/\text{hour}$. This shows that the estimated values of $p_1$ and $p_2$ are close to those obtained by fitting.

\

\section{Conclusion}
In conclusion, given that the growth diagram of diamond is very limited, as compared to standard CVD of, say, silicon, thin film growth in trenches was found to be strikingly non-conformal. Moreover, void formation and sliding/cracking planes were observed. Such non-conformal growths would result in deteriorating effects in thermal and electrochemical application of diamond thin films, where dense trench filling or uniform coatings are crucial to attain.

For the triangular trench (V-shaped), an explicit analytical model was constructed, using combining continuum diffusion with modified chemical surface kinetics. The model does not contain free fitting parameters and only uses values published and well-accepted in relevant diamond CVD literature. In short, our chemistry calculations show that the main limitation preventing conformal film growth was the limited methyl transport to the bottom of the trench due to a relatively fast consumption of methyl relative to its mean free path. 

When the model is extended by modifying Goodwin's growth rate equation to have no desorption of carbon, an excellent match between the experimental data and the model is obtained. It is noted that, in a similar fashion, the constructed model can be extended (adjustments to boundary conditions and shape function might be necessary) for other geometries/aspect ratios and plasma chemistry conditions in diamond CVD reactors.


\section*{Supplementary Material}
The code for the moving boundary simulations, including fitting, can be found on GitHub repository StoffelJanssens/Trench\_Growth\_2026.git
\\
\\

\section*{Acknowledgments}
We would like to thank Drs. Dongsung Kim, Heather Andrews and Chun-Chieh Chang (all of Los Alamos National Lab) for useful discussions and early trench microfabrication and electron microscopy, Prof. Tim Hogan (MSU) for his assistance with cleanroom procedures. Sample imaging was carried out at the MSU College of Natural Science Center for Advanced Microscopy. This work was supported in parts by the U.S. Department of Energy Office of Science, High Energy Physics under Cooperative Agreement Award No. DE-SC0018362, by Los Alamos National Lab contract to MSU, by Michigan State University through Strategic Partnership Grant, and by the National Science Foundation (No. CMMI 2512061).

\bibliography{TrenchBibTex}

@article{LANL0,
  title={Operation of an ungated diamond field-emission array cathode in a L-band radiofrequency electron source},
  author={Piot, P and Brau, CA and Choi, BK and Blomberg, B and Gabella, WE and Ivanov, B and Jarvis, J and Mendenhall, MH and Mihalcea, D and Panuganti, H and others},
  journal={Applied Physics Letters},
  volume={104},
  number={26},
  year={2014},
  publisher={AIP Publishing}
}

@article{LANL1,
  title={Shaped beams from diamond field-emitter array cathodes},
  author={Andrews, Heather and Nichols, Kimberley and Kim, Dongsung and Simakov, Evgenya I and Antipov, Sergey and Chen, Gongxiaohui and Conde, Manoel and Doran, Darrel and Ha, Gwanghui and Liu, Wanming and others},
  journal={IEEE Transactions on Plasma Science},
  volume={48},
  number={7},
  pages={2671--2675},
  year={2020},
  publisher={IEEE}
}

@article{LANL2,
  title={Demonstration of transport of a patterned electron beam produced by diamond pyramid cathode in an rf gun},
  author={Nichols, KE and Andrews, Heather Lynn and Kim, Dongsung and Simakov, Evgenya Ivanovna and Conde, Manoel and Doran, Darrell Scott and Ha, Gwanghui and Liu, Wanming and Power, JF and Shao, Jiahang and others},
  journal={Applied Physics Letters},
  volume={116},
  number={2},
  year={2020},
  publisher={AIP Publishing}
}

@article{LANL3,
  title={Effect of material composition of diamond field emission array cathodes on quality of transversely shaped beams},
  author={Schneider, Mitchell E and Andrews, Heather and Baryshev, Sergey V and Jevarjian, Emily and Kim, Dongsung and Nichols, Kimberley and Posos, Taha Y and Pettes, Michael and Power, John and Shao, Jiahang and others},
  journal={Applied Physics Letters},
  volume={122},
  number={5},
  year={2023},
  publisher={AIP Publishing}
}

@article{baryshev2023scalable,
  title={Scalable production and supply chain of diamond wafers using microwave plasma: a mini-review},
  author={Baryshev, Sergey V and Muehle, Matthias},
  journal={IEEE Transactions on Plasma Science},
  volume={52},
  number={4},
  pages={1082--1103},
  year={2023},
  publisher={IEEE}
}

@article{BohrPaper,
	title = {On the Constitution of Atoms and Molecules.},
	journal = {Philosophical Magazine},
	author = {Niels Bohr},
    volume={26},
	month = nov,
	year = {1913},
	pages = {1--875},
}

@book{jarvis2009development,
  title={Development of high-brightness electron sources for free-electron lasers},
  author={Jarvis, Jonathan D},
  year={2009},
  publisher={Vanderbilt University}
}

@article{grotjohn_electron_2000,
	title = {Electron density in moderate pressure diamond deposition discharges},
	volume = {9},
	issn = {0925-9635},
	url = {https://www.sciencedirect.com/science/article/pii/S0925963599002113},
	doi = {10.1016/S0925-9635(99)00211-3},
	number = {3},
	urldate = {2026-08-13},
	journal = {Diamond and Related Materials},
	author = {Grotjohn, T. A. and Asmussen, J. and Sivagnaname, J. and Story, D. and Vikharev, A. L. and Gorbachev, A. and Kolysko, A.},
	month = apr,
	year = {2000},
	pages = {322--327},
}

@article{cale_1990,
	title = {Free molecular transport and deposition in long rectangular trenches},
	volume = {68},
	issn = {0021-8979},
	url = {https://doi.org/10.1063/1.346328},
	doi = {10.1063/1.346328},
	number = {7},
	urldate = {2026-06-23},
	journal = {J. Appl. Phys.},
	author = {Cale, T. S. and Raupp, G. B. and Gandy, T. H.},
	month = oct,
	year = {1990},
	pages = {3645--3652},
}

@article{grotjohn_scaling_2005,
	series = {Proceedings of {Diamond} 2004, the 15th {European} {Conference} on {Diamond}, {Diamond}-{Like} {Materials}, {Carbon} {Nanotubes}, {Nitrides} and {Silicon} {Carbide}},
	title = {Scaling behavior of microwave reactors and discharge size for diamond deposition},
	volume = {14},
	issn = {0925-9635},
	url = {https://www.sciencedirect.com/science/article/pii/S0925963504004686},
	doi = {10.1016/j.diamond.2004.12.017},
	number = {3},
	urldate = {2026-03-23},
	journal = {Diamond and Related Materials},
	author = {Grotjohn, T. and Liske, R. and Hassouni, K. and Asmussen, J.},
	month = mar,
	year = {2005},
	pages = {288--291},
}

@article{angus_relationship_1995,
	title = {Relationship of {Processing} {Conditions} to {Growth} {Rate} and {Quality} of {Diamond} {Grown} by {Chemical} {Vapor} {Deposition}},
	volume = {383},
	issn = {0272-9172, 1946-4274},
	url = {https://www.cambridge.org/core/journals/mrs-online-proceedings-library-archive/article/relationship-of-processing-conditions-to-growth-rate-and-quality-of-diamond-grown-by-chemical-vapor-deposition/F27E7E34597FB0F386370F23F2802322},
	doi = {10.1557/PROC-383-45},
	language = {en},
	urldate = {2026-05-28},
	journal = {MRS Online Proceedings Library (OPL)},
	author = {Angus, John C. and Cassidy, William D. and Wang, Long and Wang, Yaxin and Evans, Edward and Kovach, Christopher S. and Tamor, Michael A.},
	month = jan,
	year = {1995},
	pages = {45},
}

@article{goodwin_scaling_1993-1,
	title = {Scaling laws for diamond chemical‐vapor deposition. {I}. {Diamond} surface chemistry},
	volume = {74},
	issn = {0021-8979},
	url = {https://doi.org/10.1063/1.355063},
	doi = {10.1063/1.355063},
	number = {11},
	urldate = {2024-07-23},
	journal = {Journal of Applied Physics},
	author = {Goodwin, D. G.},
	month = dec,
	year = {1993},
	pages = {6888--6894},
}

@article{goodwin_scaling_1993-2,
	title = {Scaling laws for diamond chemical‐vapor deposition. {II}. {Atomic} hydrogen transport},
	volume = {74},
	issn = {0021-8979},
	url = {https://doi.org/10.1063/1.355064},
	doi = {10.1063/1.355064},
	number = {11},
	urldate = {2026-01-19},
	journal = {J. Appl. Phys.},
	author = {Goodwin, D. G.},
	month = dec,
	year = {1993},
	pages = {6895--6906},
}

@article{nikhar_dynamic_2020,
	title = {Dynamic graphitization of ultra-nano-crystalline diamond and its effects on material resistivity},
	volume = {128},
	issn = {0021-8979, 1089-7550},
	url = {https://pubs.aip.org/jap/article/128/23/235305/288243/Dynamic-graphitization-of-ultra-nano-crystalline},
	doi = {10.1063/5.0029132},
	language = {en},
	number = {23},
	urldate = {2023-07-19},
	journal = {Journal of Applied Physics},
	author = {Nikhar, Tanvi and Rechenberg, Robert and Becker, Michael F. and Baryshev, Sergey V.},
	month = dec,
	year = {2020},
	pages = {235305},
}

@article{hemawan_improved_2010,
	title = {Improved microwave plasma cavity reactor for diamond synthesis at high-pressure and high power density},
	volume = {19},
	issn = {0925-9635},
	url = {https://www.sciencedirect.com/science/article/pii/S0925963510002621},
	doi = {10.1016/j.diamond.2010.07.005},
	number = {12},
	urldate = {2024-07-18},
	journal = {Diamond and Related Materials},
	author = {Hemawan, K. W. and Grotjohn, T. A. and Reinhard, D. K. and Asmussen, J.},
	month = dec,
	year = {2010},
	pages = {1446--1452},
}

@article{gu_microwave_2012,
	title = {Microwave plasma reactor design for high pressure and high power density diamond synthesis},
	volume = {24},
	issn = {0925-9635},
	url = {https://www.sciencedirect.com/science/article/pii/S0925963512000362},
	doi = {10.1016/j.diamond.2012.01.026},
	urldate = {2024-07-18},
	journal = {Diamond and Related Materials},
	author = {Gu, Yajun and Lu, J. and Grotjohn, T. and Schuelke, T. and Asmussen, J.},
	month = apr,
	year = {2012},
	pages = {210--214},
}

@article{zuo_investigation_2008,
	title = {Investigation of diamond deposition uniformity and quality for freestanding film and substrate applications},
	volume = {17},
	issn = {0925-9635},
	url = {https://www.sciencedirect.com/science/article/pii/S0925963508000307},
	doi = {10.1016/j.diamond.2007.12.069},
	number = {3},
	urldate = {2024-07-18},
	journal = {Diamond and Related Materials},
	author = {Zuo, S. S. and Yaran, M. K. and Grotjohn, T. A. and Reinhard, D. K. and Asmussen, J.},
	month = mar,
	year = {2008},
	pages = {300--305},
}

@article{malakoutian_diamond_2025,
	title = {Diamond thermal matrix demonstration for two-tier {3D} integrated circuits},
	volume = {13},
	issn = {2166-532X},
	url = {https://doi.org/10.1063/5.0260085},
	doi = {10.1063/5.0260085},
	number = {4},
	urldate = {2026-08-07},
	journal = {APL Mater.},
	author = {Malakoutian, M. and Lyu, J. and Kasperovich, A. and Soman, R. and Woo, K. and Sinha, N. and Sena, H. and Chowdhury, S.},
	month = apr,
	year = {2025},
	pages = {041108},
}

@article{Janssens_2025,
title = {Probing growth precursor diffusion lengths by inter-surface diffusion},
journal = {Comput. Phys. Commun.},
volume = {314},
pages = {109671},
year = {2025},
doi = {https://doi.org/10.1016/j.cpc.2025.109671},
author = {S. D. Janssens and F. S. {Forte Neto} and D. V\'azquez-Cort\'es and F. P. Duda and E. Fried}
}

@article{KOHpaper,
	title = {Precise mask alignment to the crystallographic orientation of silicon wafers using wet anisotropic etching},
	volume = {6},
	issn = {0960-1317},
	url = {https://dx.doi.org/10.1088/0960-1317/6/2/011},
	doi = {10.1088/0960-1317/6/2/011},
	language = {en},
	number = {2},
	urldate = {2025-04-25},
	journal = {J. Micromech. Microeng.},
	author = {Vangbo, Mattias and Bäcklund, Ylva},
	month = jun,
	year = {1996},
	pages = {279},
}

@BOOK{StruchBOOK,
title       = "Macroscopic Transport Equations for Rarefied Gas Flows",
author      = "Henning Struchtrup",
publisher   = "Springer",
year        = 2005,
}

@BOOK{BirdBOOK,
title       = "Transport Phenomena",
author      = "Bird, R.B. and Stewart, W.E. and Lightfoot, E.N.",
publisher   = "John Wiley and Sons Inc",
year        = 1960,
}

@book{AngelBOOK,
    author = "Angel Yanguas-Gil",
    title = "Growth and Transport in Nanostructured Materials: Reactive Transport in PVD, CVD, and ALD",
    publisher = "Springer",
    year = 2017
}

@article{williams_characterization_1989,
	title = {Characterization of diamond thin films: {Diamond} phase identification, surface morphology, and defect structures},
	volume = {4},
	issn = {0884-2914, 2044-5326},
	shorttitle = {Characterization of diamond thin films},
	url = {http://link.springer.com/10.1557/JMR.1989.0373},
	doi = {10.1557/JMR.1989.0373},
	language = {en},
	number = {2},
	urldate = {2023-12-07},
	journal = {J. Mater. Res.},
	author = {Williams, B. E. and Glass, J. T.},
	month = apr,
	year = {1989},
	pages = {373--384},
}

@article{birrell_interpretation_2005,
	title = {Interpretation of the {Raman} spectra of ultrananocrystalline diamond},
	volume = {14},
	issn = {0925-9635},
	url = {https://www.sciencedirect.com/science/article/pii/S0925963504002596},
	doi = {10.1016/j.diamond.2004.07.012},
	number = {1},
	urldate = {2023-12-07},
	journal = {Diamond and Related Materials},
	author = {Birrell, James and Gerbi, J. E. and Auciello, O. and Gibson, J. M. and Johnson, J. and Carlisle, J. A.},
	month = jan,
	year = {2005},
	pages = {86--92},
}

@article{knight_characterization_1989,
	title = {Characterization of diamond films by {Raman} spectroscopy},
	volume = {4},
	issn = {2044-5326},
	url = {https://doi.org/10.1557/JMR.1989.0385},
	doi = {10.1557/JMR.1989.0385},
	language = {en},
	number = {2},
	urldate = {2023-12-07},
	journal = {Journal of Materials Research},
	author = {Knight, Diane S. and White, William B.},
	month = mar,
	year = {1989},
	pages = {385--393},
}

@article{wang_pyrite_1996,
	title = {Pyrite formation under conditions approximating those in anoxic sediments {I}. {Pathway} and morphology},
	volume = {52},
	issn = {0304-4203},
	url = {https://www.sciencedirect.com/science/article/pii/0304420395000828},
	doi = {10.1016/0304-4203(95)00082-8},
	number = {2},
	urldate = {2026-11-19},
	journal = {Marine Chemistry},
	author = {Wang, Qiwei and Morse, John W.},
	month = apr,
	year = {1996},
	pages = {99--121},
}

@article{kondoh_surface_1993,
	title = {Surface reaction kinetics of gas‐phase diamond growth},
	volume = {73},
	issn = {0021-8979},
	url = {https://doi.org/10.1063/1.353011},
	doi = {10.1063/1.353011},
	number = {6},
	urldate = {2026-11-17},
	journal = {J. Appl. Phys.},
	author = {Kondoh, Eiichi and Ohta, Tomohiro and Mitomo, Tohru and Ohtsuka, Kenichi},
	month = mar,
	year = {1993},
	pages = {3041--3046},
}

@article{chandran_fabrication_2017,
	title = {Fabrication of microchannels in polycrystalline diamond using pre-fabricated {Si} substrates},
	volume = {122},
	issn = {0021-8979},
	url = {https://doi.org/10.1063/1.5006608},
	doi = {10.1063/1.5006608},
	number = {14},
	urldate = {2026-09-30},
	journal = {J. Appl. Phys.},
	author = {Chandran, Maneesh and Elfimchev, Sergey and Michaelson, Shaul and Akhvlediani, Rozalia and Ternyak, Orna and Hoffman, Alon},
	month = oct,
	year = {2017},
	pages = {145303},
}

@book{SuttonBOOK,
    author = "George P. Sutton",
    title = "Rocket Propulsion Elements: An Introduction to the Engineering of Rockets",
    publisher = "John Wiley and Sons",
    year = 1992
}

@incollection{ButlerCHP,
    author = "David Goodwin, James Butler",
    title = "Theory of Diamond Chemical Vapor Deposition",
    booktitle = "Handbook of Industrial Diamonds and Diamond Films",
    publisher = "Marcel Dekker, Inc.",
    year = 1998,
    pages = "527-581",
}

@BOOK{PlasmaBOOK,
  title     = "Introduction to Plasma Physics and Controlled Fusion: Volume 1: Plasma Physics",
  author    = "Francis Chen",
  publisher = "Springer",
  year      =  2006,
}

@BOOK{LiebermanBOOK,
  title     = "Principles of Plasma Discharges and Materials Processing",
  author    = "Michael A. Lieberman and Allan J. Lichtenberg",
  publisher = "John Wiley and Sons Inc",
  year      =  2005,
}

@article{abelson_new_2020,
	title = {New strategies for conformal, superconformal, and ultrasmooth films by low temperature chemical vapor deposition},
	volume = {38},
	issn = {0734-2101},
	url = {https://doi.org/10.1116/6.0000035},
	doi = {10.1116/6.0000035},
	number = {3},
	urldate = {2025-03-11},
	journal = {Journal of Vacuum Science \& Technology A},
	author = {Abelson, John R. and Girolami, Gregory S.},
	month = apr,
	year = {2020},
	pages = {030802},
}

@article{Angel_HighlyConformalPart2_2009,
	title = {Highly conformal film growth by chemical vapor deposition. {II}. {Conformality} enhancement through growth inhibition},
	volume = {27},
	issn = {0734-2101},
	url = {https://doi.org/10.1116/1.3207746},
	doi = {10.1116/1.3207746},
	number = {5},
	urldate = {2025-03-20},
	journal = {Journal of Vacuum Science \& Technology A},
	author = {Yanguas-Gil, A. and Kumar, N. and Yang, Y. and Abelson, J. R.},
	month = sep,
	year = {2009},
	pages = {1244--1248},
}

@article{Angel_HighlyConformalPart1_2009-1,
	title = {Highly conformal film growth by chemical vapor deposition. {I}. {A} conformal zone diagram based on kinetics},
	volume = {27},
	issn = {0734-2101},
	url = {https://doi.org/10.1116/1.3207745},
	doi = {10.1116/1.3207745},
	number = {5},
	urldate = {2026-03-18},
	journal = {J. Vac. Sci. Technol. A},
	author = {Yanguas-Gil, A. and Yang, Y. and Kumar, N. and Abelson, J. R.},
	month = sep,
	year = {2009},
	pages = {1235--1243},
}

@article{soleimanzadeh_seed_2021,
	title = {Seed {Dibbling} {Method} for the {Growth} of {High}-{Quality} {Diamond} on {GaN}},
	volume = {13},
	issn = {1944-8244},
	url = {https://doi.org/10.1021/acsami.1c08761},
	doi = {10.1021/acsami.1c08761},
	number = {36},
	urldate = {2024-07-10},
	journal = {ACS Appl. Mater. Interfaces},
	publisher = {American Chemical Society},
	author = {Soleimanzadeh, Reza and Naamoun, Mehdi and Floriduz, Alessandro and Khadar, Riyaz Abdul and van Erp, Remco and Matioli, Elison},
	month = sep,
	year = {2021},
	pages = {43516--43523},
}

@patent{KangEtAlDiamondEmitter,
author      = {Weng Poo, Kang and Jimmy Lee, Davidson and David V., Kerns Jr.},
title       = {Mold Method For Forming Vacuum Field Emitters And Method For Forming Diamond Emitters},
number      = {6,132,278},
nationality = {United States of America},
year        = {2000},
month       = {Oct},
day         = {17}
}

@article{fan_gan--diamond_2025,
	title = {{GaN}-on-diamond technology for next-generation power devices},
	volume = {2},
	issn = {3004-8680},
	url = {https://doi.org/10.1007/s44275-024-00022-z},
	doi = {10.1007/s44275-024-00022-z},
	language = {en},
	number = {1},
	urldate = {2026-09-30},
	journal = {Moore and More},
	author = {Fan, Kangkai and Guo, Jiachang and Huang, Zihao and Xu, Yu and Huang, Zengli and Xu, Wei and Wang, Qi and Lin, Qiubao and Li, Xiaohua and Liu, Hezhou and Liu, Xinke},
	month = mar,
	year = {2025},
	pages = {8},
}

\end{document}